\ifdefined\wcldraft
 \documentclass[journal,onecolumn,draftcls,12pt]{IEEEtran}
\else
  \documentclass[journal]{IEEEtran}
\fi

\usepackage{amsmath,amssymb,amsthm}
\usepackage{graphicx}
\usepackage{booktabs}
\usepackage{cite}
\usepackage[dvipsnames]{xcolor}
\usepackage{tikz}
\usetikzlibrary{positioning,arrows.meta}
\usepackage[hidelinks]{hyperref}
\usepackage{etoolbox}

\newtheorem{lemma}{Lemma}
\newtheorem{proposition}{Proposition}
\newtheorem{corollary}{Corollary}

\DeclareMathOperator{\med}{med}
\DeclareMathOperator{\MAD}{MAD}
\DeclareMathOperator*{\argmin}{arg\,min}
\newcommand{\method}{PIN-WD}            
\newcommand{\thbase}{\text{VS-Haar}}
\newcommand{\snrstar}{\mathrm{SNR}^{\star}}
\newcommand{\CA}[2]{\mathrm{CA}(#1,#2)}
\newcommand{\abar}{\bar a}
\newcommand{\ahat}{\hat{\bar a}}

\makeatletter
\patchcmd{\abstract}{---}{:\ }{}{}
\patchcmd{\IEEEkeywords}{---}{:\ }{}{}
\makeatother

\ifdefined\wcldraft\fi
\begin{document}
\bstctlcite{IEEEexample:BSTcontrol}

\title{Queueing-Physics Aided Wavelet Denoising\\ of Wireless Network Traffic\\ Under Class-A Interference}

\author{Priyalakshmi~Sheela,
        Indrakshi~Dey,~\IEEEmembership{Senior~Member,~IEEE,}
        Mohamed~Khalafalla~Hassan,
        and~Peter~Phelan%
\thanks{This work was supported in part by the EU Marie Sk{\l}odowska-Curie Actions (MSCA) COALESCE Project under Grant Agreement No.~101130739, in part by the US-Ireland R\&D Partnership Programme under Grant RI-SFI-23/US/3924, and in part by Taighde \'{E}ireann - Research Ireland under Grant 13/RC/2077\_P2. (Corresponding author: Priyalakshmi Sheela.)}%
\thanks{P. Sheela and P. Phelan are with the Walton Institute, South East Technological University, Waterford, Ireland (e-mail: priyalakshmi.sheela@setu.ie).
I. Dey is with the Department of Computing and Mathematics, South East Technological University, Waterford, Ireland. M.~K.~Hassan is with the School of Computing, National College of Ireland, Dublin.

\textit{This work has been submitted to the IEEE for review.
Copyright may be transferred without notice, after which this version may no longer be accessible.} }%
}

\maketitle

\begin{abstract}
Automated management of current wireless networks relies on traffic measurements, which impulsive interference corrupts. Wavelet denoisers clean them with thresholds set by the median absolute deviation (MAD). In this letter, we derive a tractable expression for this MAD under Class-A interference for 1) sparse interference, where it lies up to 18~dB below the noise level, and 2) high signal-to-noise ratio (SNR), where it follows the traffic fluctuation. We propose physics-informed wavelet denoising (PIN-WD), whose SNR gains of 10.8 and 10.1~dB on simulated and real traffic exceed the best existing denoiser by 3.3 and 3.1~dB.
\end{abstract}

\begin{IEEEkeywords}
Impulsive noise, Middleton Class A, wavelet denoising, noise-scale estimation, wireless network traffic, physics-informed learning.
\end{IEEEkeywords}

\section{Introduction}

\IEEEPARstart{I}{mpulsive} interference, generated by man-made electromagnetic sources, arises in wireless environments as short bursts of high power superimposed on a weak Gaussian background~\cite{blackard1993}, and is classically modeled by the Middleton Class-A (CA) law~\cite{middleton1977}. Per-cell traffic series aggregated from call detail records (CDRs) drive the data-driven management of current wireless networks~\cite{xu2017,barlacchi2015}, which increasingly relies on artificial intelligence~\cite{letaief2019}, so interference that survives denoising enters every downstream decision as traffic. In this letter, such series are corrupted by additive CA noise and by blockwise drift of the traffic, and inference relies on the corrupted series alone.

Wavelet shrinkage~\cite{donoho1994,donoho1995adapting,chang2000adaptive} is the standard tool for such blind denoising. It thresholds the wavelet coefficients at multiples of a noise scale, conventionally the median absolute deviation (MAD) of the finest detail coefficients divided by $0.6745$, the MAD of a standard normal variable~\cite{donoho1994}. The MAD is robust to a sparse signal in Gaussian noise. However, under CA interference most samples carry only the weak Gaussian background, and CDR counts carry an intrinsic fluctuation of their own, which the MAD merges with weak noise.

The state of the art adapts either the threshold or the data: Stein unbiased risk estimate (SURE) thresholding~\cite{donoho1995adapting} and BayesShrink~\cite{chang2000adaptive} adapt the threshold per level, robust variants use a Huber criterion~\cite{sardy2001} or outlier removal~\cite{liu2004}, and the CA parameters admit expectation-maximization estimates~\cite{zabin1991}. These denoisers retain the MAD scale or one of its high-breakdown alternatives~\cite{rousseeuw1993}, whose behavior under CA interference remains open, to the best of our knowledge.

The primary contribution of this letter is to derive a tractable expression for the MAD scale under CA interference, together with a fluctuation ceiling for MAD-thresholded denoising of CDR counts. Towards this end, we obtain the CA law of Haar wavelet details and the MAD of a CA variate, and propose physics-informed wavelet denoising (\method), which fits a queueing-consistent traffic mean and separates the noise from the traffic fluctuation by their signatures across wavelet levels. Finally, numerical results are used to corroborate this analysis and to compare \method{} with the state of the art, both for a queueing simulator with a known noise level and for real traffic from Milan. Both analytical and numerical results revealed that the MAD reduces to the Gaussian background once more than half of the finest details are impulse-free, whereas the \method{} scale stays within 4\,\% of the true noise level up to 20~dB of signal-to-noise ratio (SNR).

\section{System Model}
\label{sec:model}

We consider the per-cell traffic of a wireless network, observed as a CDR count series over one week with time index $t=0,\dots,T-1$ and $T=1\,008$ ten-minute bins. The observation can be written as
\begin{equation}
  y_t = x_t + n_t + d_t ,
  \label{eq:obs}
\end{equation}
where $x_t$, $n_t$ and $d_t$ denote the clean CDR count, the noise and the drift, respectively.\footnote{$\lVert\mathbf{u}\rVert$ is the Euclidean norm of a vector $\mathbf{u}$, $\med(\mathbf{u})$ its median and $\MAD(\mathbf{u})=\med\lvert\mathbf{u}-\med(\mathbf{u})\rvert$ its median absolute deviation; $\Phi(z)$ is the standard normal cumulative distribution function and $\Phi^{-1}$ its inverse; $\mathcal{N}(\mu,\sigma^2)$ is the normal distribution with mean $\mu$ and variance $\sigma^2$; $\mathbb{E}[u\mid\lambda]$ and $\mathrm{Var}(u\mid\lambda)$ are the expectation and variance given $\lambda$; $\Delta y_t=y_t-y_{t-1}$; $I$ is the identity.}

\subsection{Traffic Signal Model}
Let $\lambda(t)$ represent the session arrival rate, with one daily profile per day type (weekday or weekend) and a day-level random effect. A session belongs to class $k\in\{1,2\}$ with probability $p_k$, has an exponential lifetime with departure rate $\mu_k$, transfers data at a log-normal rate, and emits a record at its start and end, every 15~min and every 5~MB. The expected number $m_k(t)$ of active class-$k$ sessions is given by the $M_t/H_2/\infty$ queue (time-varying Poisson arrivals, two-phase hyperexponential holding times, infinitely many servers)~\cite{eick1993},
\begin{equation}
  \dot m_k(t) = p_k\lambda(t)-\mu_k m_k(t),
  \label{eq:ode}
\end{equation}
and the expected count $\abar_b=\mathbb{E}[x_b\mid\lambda]$ of bin $b$ is a linear functional of $\lambda$. Using the Campbell theorem, the conditional variance can be expressed as $\mathrm{Var}(x_b\mid\lambda)=D_b\abar_b$ with dispersion $D_b\ge1$, so the fluctuation $\chi=x-\abar$ is heteroscedastic and positively correlated in time, in contrast to white noise (proof in the supplementary material).

\subsection{Interference and Drift Model}
The noise $n$ is independent and identically distributed (i.i.d.)\ CA, denoted by $\CA{A}{\Gamma}$, with impulsive index $A$ (mean number of active interferers per sample), Gaussian-to-impulsive power ratio $\Gamma$ and variance $\sigma_n^2$, and its conditional distribution is given by~\cite{middleton1977},
\begin{equation}
  n_t\mid\nu_t\sim\mathcal{N}\!\Bigl(0,\sigma_n^2\tfrac{\nu_t/A+\Gamma}{1+\Gamma}\Bigr),\quad \nu_t\sim\mathrm{Poisson}(A),
  \label{eq:classA}
\end{equation}
where $\nu_t$ is the number of active interferers at time $t$, $\sigma_n^2=P_x10^{-\mathrm{SNR}/10}$ and $P_x$ denotes the power of the clean signal. Additive white Gaussian noise (AWGN) is the limit $A\to\infty$. The drift $d$ is active on one contiguous block of 4 to 13 cells and 101 to 353 bins, and is a mean shift, a variance increase, a re-quantization (structural drift) or a burst of impulses (tail drift), scaled to the robust spread of $x+n$.

\subsection{Performance Measure}
The estimand is the drift-free $x$, and the denoising gain of an estimate $\hat x$ can be defined as,
\begin{equation}
  \Delta\mathrm{SNR}=10\log_{10}\bigl(\lVert x-y\rVert^2/\lVert x-\hat x\rVert^2\bigr)\ \mathrm{dB},
  \label{eq:dsnr}
\end{equation}
computed per trajectory and averaged over the test trajectories.

\section{Noise-Scale Analysis}
\label{sec:mad}

\subsection{MAD Scale Under CA Interference}
\begin{lemma}\label{lem:haar}
Under~\eqref{eq:classA}, the level-$l$ coefficients of the orthonormal Haar transform of $n$ are i.i.d.\ $\CA{2^lA}{\Gamma}$ with variance $\sigma_n^2$.
\end{lemma}
\begin{IEEEproof}
Given $\nu$, a level-$l$ coefficient is Gaussian with variance $\sigma_n^2\bigl(N/(2^lA)+\Gamma\bigr)/(1+\Gamma)$, where $N\sim\mathrm{Poisson}(2^lA)$ is the sum of $\nu_t$ over its $2^l$ samples; coefficients at different positions use disjoint samples.
\end{IEEEproof}

\begin{proposition}\label{prop:mad}
Let $n\sim\CA{A}{\Gamma}$, $\omega_m=e^{-A}A^m/m!$ the probability of $m$ active interferers and $v_m=(m/A+\Gamma)/(1+\Gamma)$. The MAD scale $\med\lvert n\rvert/\Phi^{-1}(\tfrac34)$ equals $\varsigma(A,\Gamma)\,\sigma_n$, with the scale factor $\varsigma=q^\star/\Phi^{-1}(\tfrac34)$ and $q^\star$ the unique root of
\begin{equation}
  \textstyle\sum_{m\ge0}\omega_m\bigl[2\Phi\bigl(q/\sqrt{v_m}\bigr)-1\bigr]=\tfrac12 .
  \label{eq:root}
\end{equation}
As $A\to\infty$, $\varsigma\to1$. If $A<\ln2$, then as $\Gamma\to0$
\begin{equation}
  \varsigma(A,\Gamma)=\sqrt{\tfrac{\Gamma}{1+\Gamma}}\;\frac{\Phi^{-1}\bigl(\tfrac12+\tfrac14e^{A}\bigr)}{\Phi^{-1}(\tfrac34)}\bigl(1+o(1)\bigr),
  \label{eq:asym}
\end{equation}
with $o(1)$ a term that vanishes as $\Gamma\to0$, whereas for $A>\ln2$, $\varsigma$ stays above a positive constant.
\end{proposition}
\begin{IEEEproof}[Proof sketch]
If $A<\ln2$, more than half of the samples are interferer-free ($e^{-A}>\frac12$), so the median of $\lvert n\rvert$ follows the Gaussian background of variance $\sigma_n^2\Gamma/(1+\Gamma)$. Full proofs are in the supplementary material.
\end{IEEEproof}

\begin{figure}[!t]
  \centering
  \includegraphics[width=\columnwidth]{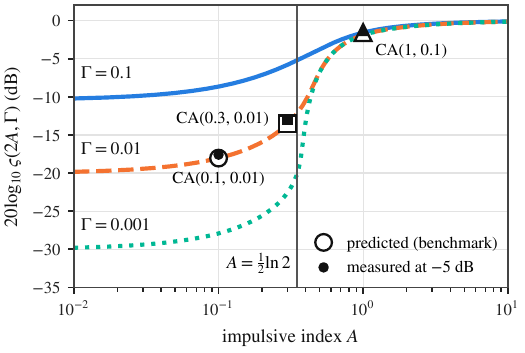}
  \caption{$\varsigma(2A,\Gamma)$ of level-1 Haar details as a function of $A$, from~\eqref{eq:root}, with varying $\Gamma$. Hollow markers: predicted for the three CA conditions of the benchmark; filled markers: measured median on the simulated test set at $-5$~dB.}
  \label{fig:mad}
\end{figure}

By Lemma~\ref{lem:haar}, the MAD of the level-$l$ Haar details, which sets the universal threshold~\cite{donoho1994}, has the factor $\varsigma(2^lA,\Gamma)$ and therefore reduces to the order of $\sqrt\Gamma$ for $A<2^{-l}\ln2$. The impact of $A$ and $\Gamma$ on $\varsigma$ is examined in Fig.~\ref{fig:mad}. For $\CA{0.1}{0.01}$, the most impulsive condition of our benchmark, an interferer hits a sample with probability $1-e^{-0.1}=9.5\,\%$ and a level-1 Haar detail with probability $1-e^{-0.2}=18.1\,\%$. Since more than half of the details are impulse-free,~\eqref{eq:root} gives $\varsigma(0.2,0.01)=0.125$, i.e., the MAD lies 18.0~dB below $\sigma_n$, and the universal threshold is about one eighth of its intended amplitude.

\subsection{Fluctuation Ceiling}
The traffic itself sets a second limit, which is given by the following corollary.
\begin{corollary}[Fluctuation ceiling]\label{cor:ceiling}
Let $d=0$, $\abar$ known, $C_\chi=\mathrm{Cov}(\chi\mid\lambda)$ the covariance matrix of $\chi$ given $\lambda$, and $\snrstar=10\log_{10}(P_x/\bar V_\chi)$ the fluctuation ceiling, with $\bar V_\chi=T^{-1}\sum_bD_b\abar_b$ the mean fluctuation variance. In terms of expected errors, the mean-only estimator $\hat x=\abar$ gains $\snrstar-\mathrm{SNR}$, which falls below zero for $\mathrm{SNR}>\snrstar$, whereas the linear minimum mean-square error (MMSE) estimator $\abar+C_\chi(C_\chi+\sigma_n^2I)^{-1}(y-\abar)$ gains at every SNR.
\end{corollary}

Under AWGN, the MAD of the finest details estimates $(\sigma_n^2+\kappa\abar)^{1/2}$ instead of $\sigma_n$, where $\kappa\abar$ is the fine-scale energy of $\chi$. Above $\snrstar$, the threshold therefore follows the traffic and removes signal.

\section{Proposed PIN-WD Denoiser}
\label{sec:method}

\begin{figure}[!t]
\centering
\resizebox{\columnwidth}{!}{%
\begin{tikzpicture}[>=Stealth, font=\small,
  blk/.style={draw, rounded corners=2pt, align=center, minimum height=1.4cm, inner sep=3pt, fill=black!5, line width=0.6pt}]
  \node (y) at (0,0) {$y$};
  \node[blk, right=0.3cm of y] (p1) {\textbf{P1}\\queueing-\\consistent mean};
  \node[blk, right=0.45cm of p1] (p2) {\textbf{P2}\\Class-A fit and\\separation};
  \node[blk, right=0.45cm of p2] (sh) {\textbf{shrinkage}\\39 windows,\\learned selection};
  \node[draw, circle, inner sep=0.6pt, line width=0.6pt, right=0.3cm of sh] (sum) {$+$};
  \node[right=0.22cm of sum] (xh) {$\hat x$};
  \draw[->, line width=0.6pt] (y) -- (p1);
  \draw[->, line width=0.6pt] (p1) -- node[above]{$r$} (p2);
  \draw[->, line width=0.6pt] (p2) -- node[above]{$\hat\sigma_n$} (sh);
  \draw[->, line width=0.6pt] (sh) -- (sum);
  \draw[->, line width=0.6pt] (sum) -- (xh);
  \draw[->, line width=0.6pt] (p1.south) -- ++(0,-0.55) -| node[pos=0.25, below]{$\ahat$} (sum.south);
\end{tikzpicture}}
\caption{Schematic of \method{} with queueing-consistent mean estimation (P1), noise-scale estimation (P2) and window-wise shrinkage of the residual $r$.}
\label{fig:block}
\end{figure}
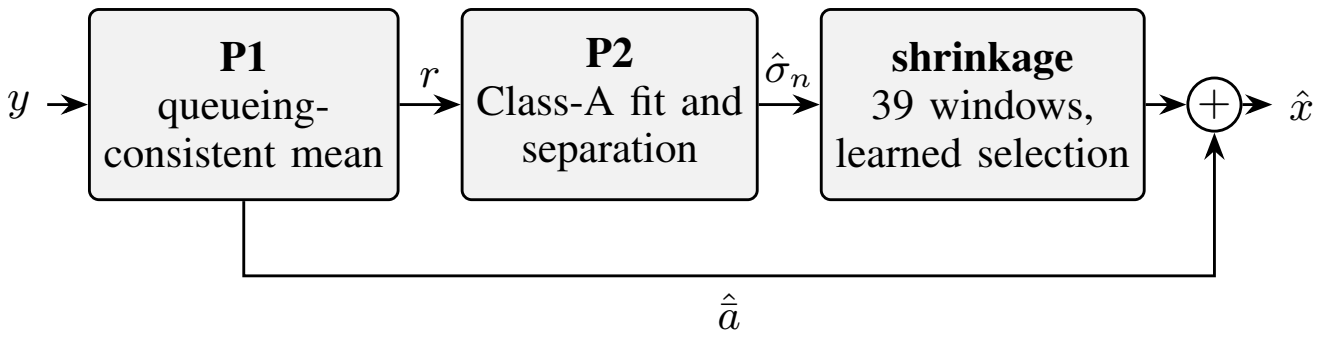

Fig.~\ref{fig:block} portrays the schematic of \method{}, which comprises a queueing-consistent mean estimator (P1) with output $\ahat$, a noise-scale estimator (P2) with output $\hat\sigma_n$, and window-wise shrinkage of the residual $r=y-\ahat$.

\subsection{Queueing-Consistent Mean Estimation (P1)}
The arrival rate is modeled with periodic cubic B-splines $B_i$, $i=1,\dots,12$ (2-h knots), one profile $\beta_c$ per day type $c$ and one level $s_\delta$ per day $\delta$, and can be written as,
\begin{equation}
  \lambda(t)=s_{\delta(t)}\textstyle\sum_{i=1}^{12}\beta_{c(\delta(t)),i}B_i\bigl(\tau(t)\bigr),\qquad \beta,s\ge0,
  \label{eq:spline}
\end{equation}
where $\delta(t)$ is the day and $\tau(t)$ the minute of the day of $t$, and $c(\delta)$ is the type of day $\delta$. Since $\abar$ is linear in $\lambda$, $\abar=\sum_\delta s_\delta X_\theta^{(\delta)}\beta_{c(\delta)}$, where $X_\theta^{(\delta)}\in\mathbb{R}^{T\times12}$ is the exact minute-grid response of the record-rate model and $\theta$ collects the session parameters ($p_k$, $\mu_k$ and the rate distribution). P1 fits $(\beta,s)$ by six alternating least-squares passes with sign constraints, using a Huber criterion with constant $k_H=1.345$~\cite{huber1964} on the robust scale $1.4826\MAD(\Delta y)/\sqrt2$, where $1.4826=1/\Phi^{-1}(\frac34)$, and a periodic second-difference penalty~\cite{eilers1996}; $\theta$ is chosen from a library of the 28 training scenarios by the P2 objective~\eqref{eq:sep}. The mean estimate thus lies in a union of cones of dimension at most 30 that obey~\eqref{eq:ode}.

\subsection{Noise-Scale Estimation (P2)}
Let $w$ denote the level-1 Haar detail coefficients of $r$. First, P2 fits the CA law to $w$ by maximum likelihood (41 mixture terms, three starts of the limited-memory Broyden-Fletcher-Goldfarb-Shanno algorithm with bounds, L-BFGS-B~\cite{byrd1995}), giving $\hat A$ (halved, by Lemma~\ref{lem:haar}), $\hat\Gamma$ and the level-1 variance $\hat s^2$, which still contains fluctuation energy. Next, P2 separates the two by their level signatures: white noise adds $\sigma_n^2$ to every level, whereas the fluctuation adds $\rho\bar m\,c_j(\theta)$ to the mean energy $E_j$ of the level-$j$ Symlet-8 (sym8) details, $j=1,\dots,5$, with fluctuation scale $\rho$, mean $\bar m$ of $\ahat$ and level signature $c_j(\theta)$ from the record-count autocovariance of the session model. P2 minimizes
\begin{multline}
  J_\theta(\sigma_n^2,\rho)=\sum_{j=1}^{5}\frac{T_j}{2}\Bigl(\frac{E_j-\sigma_n^2-\rho\bar m c_j(\theta)}{\pi_j}\Bigr)^{2}\\
  +\frac{T}{4}\Bigl(\frac{\hat s^2-\sigma_n^2-\rho\bar m c_H(\theta)}{\pi_H}\Bigr)^{2}
  +\Bigl(\frac{\ln\rho-\xi_0-\xi_1\ln\bar m}{\tau_\rho}\Bigr)^{2},
  \label{eq:sep}
\end{multline}
where $T_j$ is the number of level-$j$ coefficients, $\pi_j$ and $\pi_H$ are the current model values (four reweighting passes), $c_H$ is the Haar level-1 analog of $c_j$, and the last term is a log-normal prior on $\rho$ with mean $\xi_0+\xi_1\ln\bar m$ and standard deviation $\tau_\rho$, fitted on clean calibration trajectories. $\sigma_n^2$ has a closed form, $\ln\rho$ is searched on an 81-point grid, $\hat\theta=\argmin_\theta\min J_\theta$ and $\hat\sigma=\hat\sigma_n$. It is to be noted here that the two terms are identifiable because only the fluctuation follows the shape $c_j(\theta)$.

\subsection{Window-Wise Shrinkage and Complexity}
Windows of $W=96$ bins with a hop of 24 bins (39 per week) are thresholded in the wavelet domain on $\hat\sigma$ and combined by overlap-add (OLA): $\hat x=\ahat+\mathrm{OLA}$ of the shrunk windows of $r$. Per window, a multilayer perceptron (MLP; layers of 44, 128 and 128 units, two output heads) selects one of 48 configurations, chosen greedily from 1\,080 combinations of wavelet, depth, threshold rule and shrinkage (supplementary material), and a gain $\alpha\in[0.1,3]$ that scales the threshold. Ten of its inputs are drift-detector statistics, normalized by thresholds calibrated per noise condition and nominal SNR, so these two labels are also inputs. It is trained on simulator windows\footnote{The clean $x$ and the mean $\abar$ of the simulator serve only to train the selector and to evaluate \method{}.} to maximize its expected gain relative to the best configuration of each window.

In terms of the Landau notation $O$, P2 dominates the cost with $O(n_{\mathrm{it}}MT)$ for $n_{\mathrm{it}}$ L-BFGS-B iterations and $M=41$ mixture terms. On a laptop central processing unit (CPU), an Intel Core Ultra 7 265H, \method{} takes 233.1~ms per trajectory, 209.7~ms of which is P2, against 10.7~ms for VisuShrink with Haar wavelets ($\thbase$) and 36.7~ms for a reinforcement learning (RL) denoiser with a drift gate (DG-RL), both described in Section~\ref{sec:results}.

\section{Numerical Results and Discussion}
\label{sec:results}

We report the mean $\Delta$SNR of \method{} as a function of the noise condition and the input SNR, and compare it with five MAD-scaled denoisers: $\thbase$ (depth~2, soft universal threshold~\cite{donoho1994} on overlapping windows, with a per-window gain in $\{0.85,1,1.15\}$ chosen by a whiteness score); SURE thresholding~\cite{donoho1995adapting} and BayesShrink~\cite{chang2000adaptive} on the same windows, both also run with the P2 scale, as is $\thbase$; a Hampel identifier (half-width~3, threshold $3\MAD$)~\cite{liu2004} followed by $\thbase$; and DG-RL, in which four drift detectors gate a proximal policy optimization (PPO) agent~\cite{schulman2017ppo} that selects the wavelet, depth, threshold rule and shrinkage of each window from the options of the selector, trained on the same split (mean of five seeds). \emph{\method{} gated} applies \method{} to the trajectories flagged by a logical OR of five robust drift detectors (5\,\% false-alarm budget on validation) and $\thbase$ elsewhere. The portfolio oracle (best of the 48 configurations per window) and the linear MMSE estimator of Corollary~\ref{cor:ceiling} use the clean signal. Confidence intervals (CIs) are 95\,\% percentile intervals of a bootstrap over drift designs with $B=2\,000$ replicates~\cite{field2007}.

\subsection{Datasets and Validation}
For simulation, the source Q contains 40 traffic scenarios, drawn by Latin hypercube sampling over 17 generator parameters, with 32 cells each, split into 28 training, 4 validation and 8 test scenarios. Each field is corrupted under four noise conditions (AWGN, $\CA{0.1}{0.01}$, $\CA{0.3}{0.01}$, $\CA{1}{0.1}$), six SNRs ($-5$, 0, 5, 10, 20 and 30~dB) and five drift options (drift-free and four types), with one drift design per scenario, SNR and type. The evaluation uses the same 3\,840 test trajectories for every method (20\,\% drift-free, 40\,\% inside and 40\,\% outside a drift block). For real traffic, we take the ten-minute internet activity of the Telecom Italia dataset~\cite{barlacchi2015} for four November 2013 weeks free of public holidays. A square-week is eligible if all its 1\,008 bins are present and its 5th percentile is positive (9\,975 to 9\,998 of 10\,000 squares per week); 256 test square-weeks and 128 separate calibration squares are corrupted by the same generator (3\,840 evaluation trajectories).

\begin{figure}[!t]
  \centering
  \includegraphics[width=\columnwidth]{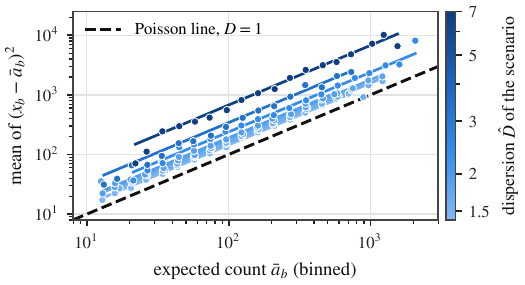}
  \caption{Binned mean of $(x_b-\abar_b)^2$ as a function of $\abar_b$ for the 32 clean cells of each of the 8 Q test scenarios (bins with at least 30 samples), colored by $\hat D$. Solid lines: $\hat D\abar_b$; dashed line: Poisson line $D=1$.}
  \label{fig:varmean}
\end{figure}

In Fig.~\ref{fig:varmean}, we establish the validity of the generator: on the 32 clean cells of each test scenario, the binned mean of $(x_b-\abar_b)^2$ grows linearly with $\abar_b$ above the Poisson line $D=1$, as Section~\ref{sec:model}-A predicts, with empirical dispersion $\hat D$ from 1.45 to 6.77 (median 1.85) and $\snrstar$ from 19.0 to 25.7~dB (Table~\ref{tab:data}). Moreover, at $-5$~dB the median ratio of the Haar MAD to $\sigma_n$ (0.132, 0.224, 0.854 and 1.009) matches Proposition~\ref{prop:mad} within 0.02 in all four conditions (Figs.~\ref{fig:mad} and~\ref{fig:scale}).

\begin{table}[!t]
\centering
\caption{Datasets and Validation Statistics (Q: Range and Median Over the 8 Test Scenarios)}
\label{tab:data}
\footnotesize
\setlength{\tabcolsep}{2.5pt}
\begin{tabular}{@{}lcc@{}}
\toprule
 & Q (simulated) & Milan (real)\\
\midrule
clean source & $M_t/H_2/\infty$ CDR model & Nov.\ 2013 activity\\
units & 40 scen.\ $\times$ 32 cells & 256 test, 128 calib.\\
train / val.\ / test & 28 / 4 / 8 scenarios & test set\\
evaluation trajectories & 3\,840 & 3\,840\\
mean count per bin $\abar$ & 138 to 367 (222) & --\\
dispersion $\hat D$ & 1.45 to 6.77 (1.85) & --\\
ceiling $\snrstar$ (dB) & 19.0 to 25.7 (23.5) & --\\
fluctuation scale $\hat\rho$ (median) & 0.74 & 0.18\\
\bottomrule
\end{tabular}
\end{table}

\begin{table}[!t]
\centering
\caption{Mean $\Delta$SNR (dB) of State-of-the-Art and Proposed Denoisers on the 3\,840 Test Trajectories per Source; Q by Noise Condition. Advantage: \method{} Minus the Best State-of-the-Art Entry}
\label{tab:main}
\footnotesize
\setlength{\tabcolsep}{3.3pt}
\begin{tabular}{@{}lcccccc@{}}
\toprule
 & \multicolumn{5}{c}{Q (simulated)} & Milan\\
\cmidrule(lr){2-6}\cmidrule(l){7-7}
 & & CA & CA & CA & & \\
denoiser & AWGN & $(.1,.01)$ & $(.3,.01)$ & $(1,.1)$ & all & all\\
\midrule
\multicolumn{7}{@{}l}{\emph{state of the art (MAD scale)}}\\
$\thbase$            & 3.89 & 0.85 & 1.92 & 3.82 & 2.62 & 2.43\\
SURE                 & 3.34 & 0.34 & 0.68 & 2.66 & 1.76 & 1.72\\
BayesShrink          & 3.58 & 0.13 & 0.48 & 2.96 & 1.79 & 1.79\\
Hampel $+\,\thbase$  & 4.57 & \textbf{12.67} & 7.81 & 5.17 & 7.56 & 6.97\\
DG-RL                & 4.87 & 1.30 & 2.60 & 4.67 & 3.36 & 3.03\\
\multicolumn{7}{@{}l}{\emph{P2 scale}}\\
$\thbase$            & 4.15 & 3.91 & 4.17 & 4.17 & 4.10 & 4.03\\
SURE                 & 3.46 & 1.06 & 2.13 & 3.15 & 2.45 & 2.45\\
BayesShrink          & 3.76 & 2.77 & 3.46 & 3.70 & 3.42 & 3.43\\
\multicolumn{7}{@{}l}{\emph{proposed (P1 $+$ P2 $+$ selector)}}\\
\method{} gated      & 6.78 & 4.29 & 4.97 & 6.66 & 5.67 & 5.14\\
\method{}            & \textbf{10.26} & 11.36 & \textbf{11.23} & \textbf{10.48} & \textbf{10.83} & \textbf{10.08}\\
\emph{advantage}   & $+5.39$ & $-1.31$ & $+3.42$ & $+5.31$ & $+3.27$ & $+3.11$\\
\midrule
\multicolumn{7}{@{}l}{\emph{bounds (clean signal)}}\\
portfolio oracle     & 11.01 & 12.20 & 11.96 & 11.20 & 11.59 & 11.46\\
linear MMSE          & 17.81 & 17.37 & 17.43 & 17.69 & 17.57 & --\\
\bottomrule
\end{tabular}
\end{table}

\subsection{Comparison With the State of the Art}
Table~\ref{tab:main} demonstrates that \method{} attains 10.83~dB on Q and 10.08~dB on Milan, i.e., 3.27 and 3.11~dB above the strongest existing denoiser, Hampel$+\thbase$, and 7.47 and 7.05~dB above DG-RL. The advantage row locates the gain: it is largest where impulses are absent or dense, 5.39~dB under AWGN and 5.31~dB under $\CA{1}{0.1}$, where outlier removal finds few isolated samples to remove, and reaches 3.42~dB under $\CA{0.3}{0.01}$. Under the sparsest condition, $\CA{0.1}{0.01}$, the impulses are isolated and Hampel$+\thbase$ leads by 1.31~dB, which motivates the combination planned in Section~\ref{sec:conclusion}. Moreover, P2 upgrades existing denoisers as a drop-in scale: it raises $\thbase$, SURE and BayesShrink by 1.48, 0.69 and 1.63~dB on Q, and $\thbase$ from 0.85 to 3.91~dB under $\CA{0.1}{0.01}$. It is worth highlighting that \method{} comes within 0.76 and 1.38~dB of the portfolio oracle at 0.23~ms per ten-minute bin, while the linear MMSE bound leaves 6.7~dB for richer mean and covariance models.

\subsection{Noise-Scale Accuracy}
\begin{figure}[!t]
  \centering
  \includegraphics[width=\columnwidth]{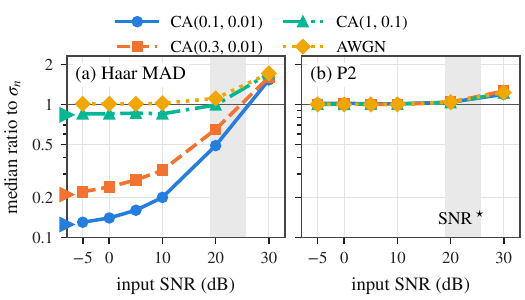}
  \caption{Median ratio of (a) the Haar MAD and (b) the P2 estimate to $\sigma_n$ as a function of input SNR on the Q test set (160 trajectories per point) with varying noise condition. Triangles: low-SNR value $\varsigma(2A,\Gamma)$; gray band: range of $\snrstar$.}
  \label{fig:scale}
\end{figure}

Fig.~\ref{fig:scale} shows that, under the two sparse CA conditions, the Haar MAD stays near its predicted low-SNR value up to 10~dB (0.13 to 0.32 of $\sigma_n$), and in every condition it grows above $\snrstar$, to 1.53 to 1.71 at 30~dB. The P2 estimate stays within 1.00 to 1.04 of $\sigma_n$ up to 20~dB and within 1.19 to 1.26 at 30~dB. This behavior is due to the fact that P2 models the impulses and the fluctuation explicitly. The high-breakdown alternatives to the MAD share its collapse: on the level-1 Haar details of pure $\CA{0.1}{0.01}$ noise, the pairwise-distance estimators $S_n$ and $Q_n$~\cite{rousseeuw1993} reach 0.14 and 0.15 of $\sigma_n$ over 2\,000 simulated weeks, against 0.125 for the MAD, as~\eqref{eq:root} predicts.

\subsection{SNR Dependence and Fluctuation Ceiling}
\begin{figure}[!t]
  \centering
  \includegraphics[width=\columnwidth]{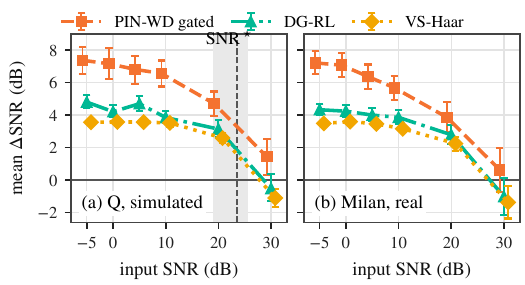}
  \caption{Mean $\Delta$SNR as a function of input SNR on (a) Q and (b) Milan (640 trajectories per point, 95\,\% CIs) with varying denoiser. Gray band and dashed line: range and median of $\snrstar$ over the Q test scenarios.}
  \label{fig:dsnr}
\end{figure}

Fig.~\ref{fig:dsnr} demonstrates that all gains decrease towards $\snrstar$. At 30~dB, above $\snrstar$ for every test scenario, $\Delta$SNR is $-1.10$~dB {[}$-1.66$, $-0.54${]} for $\thbase$ and $-0.52$~dB {[}$-1.29$, $0.35${]} for DG-RL, as Corollary~\ref{cor:ceiling} predicts for a scale that follows the fluctuation, whereas the gated variant keeps $+1.44$~dB {[}0.33, 2.55{]} on Q with the P2 scale.

\subsection{Component Ablations}
Table~\ref{tab:ablation} quantifies the contribution of each component. P1, P2 and the selector were ablated in the gated variant, whose physics branch contains them. On the trajectories that this branch processes, replacing P1 by a day-type median profile reduces the gain by 5.45~dB and replacing P2 by the MAD by 4.25~dB; part of each reduction may reflect the training of the selector on P1 residuals and P2 scales. P1 itself recovers the simulator mean $\abar$ with a median relative error of 8.3\,\% on drift-free trajectories (supplementary Table~S3). Window-wise selection adds 0.33~dB over the best fixed configuration, a label-free alternative. Gating reduces the gain by 5.16~dB on Q and 4.94~dB on Milan, because the physics branch also outperforms $\thbase$ on drift-free trajectories; it is worth mentioning that this comparison was made on the test split.

\begin{table}[!t]
\centering
\caption{Paired Change in Mean $\Delta$SNR (dB) per Component; Rows 2 to 4 From the Gated Variant (Branch on 36.0\,\% of Q; Per Proc.: Rescaled)}
\label{tab:ablation}
\footnotesize
\setlength{\tabcolsep}{3pt}
\begin{tabular}{@{}lccc@{}}
\toprule
change & Q [95\,\% CI] & Q per proc. & Milan\\
\midrule
add drift gate                    & $-5.16$ {[}$-5.54$, $-4.78${]} & --      & $-4.94$\\
P1 $\to$ day-type median$^{*}$    & $-1.96$ {[}$-2.21$, $-1.72${]} & $-5.45$ & $-1.74$\\
P2 $\to$ MAD scale$^{*}$          & $-1.53$ {[}$-1.76$, $-1.31${]} & $-4.25$ & $-1.37$\\
selector $\to$ fixed config.      & $-0.12$ {[}$-0.18$, $-0.08${]} & $-0.33$ & $-0.10$\\
\bottomrule
\multicolumn{4}{@{}l}{\scriptsize $^{*}$At inference, with the trained selector kept fixed. All Milan CIs lie below zero.}
\end{tabular}
\end{table}

On a final note, it is worth mentioning that the Milan results are based on real traffic, an index proportional to CDR counts with an operator-defined scale, where the count physics of P1 and P2 holds only approximately (median $\hat\rho=0.18$ against 0.74 on Q). With the selector trained on Q alone and only the P2 prior and the drift-feature thresholds refitted, the gain of 10.08~dB on Milan, 0.75~dB below that on Q, indicates that \method{} transfers to real traffic.

\section{Conclusion}
\label{sec:conclusion}

We have derived a tractable expression for the MAD noise scale in the presence of CA interference, together with a fluctuation ceiling for CDR counts. In the derivation, we first obtain the CA law of Haar details and then the MAD of a CA variate. We have then proposed \method{}, which replaces the MAD by a physics-informed noise scale and a queueing-consistent mean. Numerical results corroborated the analysis, and demonstrated that \method{} attains mean SNR gains of 10.8~dB on simulated and 10.1~dB on real traffic, 3.3 and 3.1~dB above the best state-of-the-art denoiser, with the largest advantage under Gaussian and dense CA noise. In future, we plan to couple impulse removal with P1 and P2 and to correct the mean shifts that P1 absorbs.

\bibliographystyle{IEEEtranNQ}
\bibliography{refs}

@IEEEtranBSTCTL{IEEEexample:BSTcontrol,
  CTLdash_repeated_names = "no"}

@article{xu2017,
  author  = {Xu, Fengli and Li, Yong and Wang, Huandong and Zhang, Pengyu and Jin, Depeng},
  title   = {Understanding Mobile Traffic Patterns of Large Scale Cellular Towers in Urban Environment},
  journal = {IEEE/ACM Trans. Netw.},
  volume  = {25}, number = {2}, pages = {1147--1161}, year = {2017},
  doi     = {10.1109/TNET.2016.2623950}}

@article{barlacchi2015,
  author  = {Barlacchi, Gianni and De Nadai, Marco and Larcher, Roberto and Casella, Antonio and Chitic, Cristiana and Torrisi, Giovanni and Antonelli, Fabrizio and Vespignani, Alessandro and Pentland, Alex and Lepri, Bruno},
  title   = {A Multi-Source Dataset of Urban Life in the City of {M}ilan and the {P}rovince of {T}rentino},
  journal = {Sci. Data},
  volume  = {2}, pages = {150055}, year = {2015},
  doi     = {10.1038/sdata.2015.55}}

@article{letaief2019,
  author  = {Letaief, Khaled B. and Chen, Wei and Shi, Yuanming and Zhang, Jun and Zhang, Ying-Jun Angela},
  title   = {The Roadmap to {6G}: {AI} Empowered Wireless Networks},
  journal = {IEEE Commun. Mag.},
  volume  = {57}, number = {8}, pages = {84--90}, year = {2019}}

@article{blackard1993,
  author  = {Blackard, Kenneth L. and Rappaport, Theodore S. and Bostian, Charles W.},
  title   = {Measurements and Models of Radio Frequency Impulsive Noise for Indoor Wireless Communications},
  journal = {IEEE J. Sel. Areas Commun.},
  volume  = {11}, number = {7}, pages = {991--1001}, year = {1993},
  doi     = {10.1109/49.233212}}

@article{middleton1977,
  author  = {Middleton, David},
  title   = {Statistical-Physical Models of Electromagnetic Interference},
  journal = {IEEE Trans. Electromagn. Compat.},
  volume  = {EMC-19}, number = {3}, pages = {106--127}, year = {1977},
  doi     = {10.1109/TEMC.1977.303527}}

@article{donoho1994,
  author  = {Donoho, David L. and Johnstone, Iain M.},
  title   = {Ideal Spatial Adaptation by Wavelet Shrinkage},
  journal = {Biometrika},
  volume  = {81}, number = {3}, pages = {425--455}, year = {1994},
  doi     = {10.1093/biomet/81.3.425}}

@article{donoho1995adapting,
  author  = {Donoho, David L. and Johnstone, Iain M.},
  title   = {Adapting to Unknown Smoothness via Wavelet Shrinkage},
  journal = {J. Amer. Statist. Assoc.},
  volume  = {90}, number = {432}, pages = {1200--1224}, year = {1995},
  doi     = {10.1080/01621459.1995.10476626}}

@article{chang2000adaptive,
  author  = {Chang, S. Grace and Yu, Bin and Vetterli, Martin},
  title   = {Adaptive Wavelet Thresholding for Image Denoising and Compression},
  journal = {IEEE Trans. Image Process.},
  volume  = {9}, number = {9}, pages = {1532--1546}, year = {2000},
  doi     = {10.1109/83.862633}}

@article{sardy2001,
  author  = {Sardy, Sylvain and Tseng, Paul and Bruce, Andrew},
  title   = {Robust Wavelet Denoising},
  journal = {IEEE Trans. Signal Process.},
  volume  = {49}, number = {6}, pages = {1146--1152}, year = {2001},
  doi     = {10.1109/78.923297}}

@article{liu2004,
  author  = {Liu, Hancong and Shah, Sirish and Jiang, Wei},
  title   = {On-Line Outlier Detection and Data Cleaning},
  journal = {Comput. Chem. Eng.},
  volume  = {28}, number = {9}, pages = {1635--1647}, year = {2004},
  doi     = {10.1016/j.compchemeng.2004.01.009}}

@article{zabin1991,
  author  = {Zabin, Serena M. and Poor, H. Vincent},
  title   = {Efficient Estimation of Class {A} Noise Parameters via the {EM} Algorithm},
  journal = {IEEE Trans. Inf. Theory},
  volume  = {37}, number = {1}, pages = {60--72}, year = {1991},
  doi     = {10.1109/18.61127}}

@article{rousseeuw1993,
  author  = {Rousseeuw, Peter J. and Croux, Christophe},
  title   = {Alternatives to the Median Absolute Deviation},
  journal = {J. Amer. Statist. Assoc.},
  volume  = {88}, number = {424}, pages = {1273--1283}, year = {1993},
  doi     = {10.2307/2291267}}

@misc{schulman2017ppo,
  author       = {Schulman, John and Wolski, Filip and Dhariwal, Prafulla and Radford, Alec and Klimov, Oleg},
  title        = {Proximal Policy Optimization Algorithms},
  howpublished = {arXiv:1707.06347 [cs.LG]},
  month        = jul,
  year         = {2017}}

@article{eick1993,
  author  = {Eick, Stephen G. and Massey, William A. and Whitt, Ward},
  title   = {The Physics of the {$M_t/G/\infty$} Queue},
  journal = {Oper. Res.},
  volume  = {41}, number = {4}, pages = {731--742}, year = {1993},
  doi     = {10.1287/opre.41.4.731}}

@article{huber1964,
  author  = {Huber, Peter J.},
  title   = {Robust Estimation of a Location Parameter},
  journal = {Ann. Math. Statist.},
  volume  = {35}, number = {1}, pages = {73--101}, year = {1964},
  doi     = {10.1214/aoms/1177703732}}

@article{eilers1996,
  author  = {Eilers, Paul H. C. and Marx, Brian D.},
  title   = {Flexible Smoothing with {B}-splines and Penalties},
  journal = {Statist. Sci.},
  volume  = {11}, number = {2}, pages = {89--121}, year = {1996},
  doi     = {10.1214/ss/1038425655}}

@article{byrd1995,
  author  = {Byrd, Richard H. and Lu, Peihuang and Nocedal, Jorge and Zhu, Ciyou},
  title   = {A Limited Memory Algorithm for Bound Constrained Optimization},
  journal = {SIAM J. Sci. Comput.},
  volume  = {16}, number = {5}, pages = {1190--1208}, year = {1995},
  doi     = {10.1137/0916069}}

@article{field2007,
  author  = {Field, C. A. and Welsh, A. H.},
  title   = {Bootstrapping Clustered Data},
  journal = {J. Roy. Statist. Soc. B},
  volume  = {69}, number = {3}, pages = {369--390}, year = {2007},
  doi     = {10.1111/j.1467-9868.2007.00593.x}}

\end{document}